\documentclass[runningheads]{llncs}
\usepackage[T1]{fontenc}
\usepackage{graphicx}
\usepackage{url}
\usepackage{booktabs}
\usepackage{array}
\usepackage{float}
\usepackage{amsmath}
\usepackage{braket}
\usepackage{quantikz}
\usepackage{amssymb}
\usepackage{enumitem}
\usepackage{comment}
\usepackage[section]{placeins}
\begin{document}
\raggedbottom
\setlength{\emergencystretch}{1em}
\title{Fewer Guesses, Expensive Guesses: The Practical Impact of Grover's Algorithm on Password Cracking}
\titlerunning{Fewer Guesses, Expensive Guesses}
%

\author{Cillian Vickers-Hayes\inst{1}, Hannah McAleese\inst{2}\orcidID{0000-0003-1016-5952} \and
Hazel Murray\inst{2,3}\orcidID{0000-0002-5349-4011}}
\authorrunning{C. Vickers-Hayes et al.}
%
\institute{Trinity College Dublin, Dublin, Ireland \\
\email{vickersc@tcd.ie} \and
Cybersecurity Research Centre, Munster Technological University, Cork, Ireland\\
\email{hannah.mcaleese@mtu.ie} \and
Cybersecurity Research Centre \& Rinn Quantum, Munster Technological University, Cork, Ireland \\
\email{hazel.murray@mtu.ie}}

\maketitle              
\begin{abstract}
Grover's algorithm is widely regarded as a significant threat to password security because it reduces the complexity of unstructured searches from \(O(N)\) to \(O(\sqrt{N})\), but does this reduction translate directly into faster password-cracking times? Using Grover's algorithm for password guessing requires the implementation and repeated execution of the password-verification function as a reversible, fault-tolerant quantum circuit. This paper analyses the computational and hardware costs that are often overlooked when evaluating the impact Grover's algorithm has on password security. We review published resource estimates for SHA-256 and related primitives, showing that, due to differences in circuit scope, the reporting of gate and depth metrics, and varying optimisation assumptions, direct comparison is not possible. This paper presents a fault-tolerant resource model used to cost each Grover iteration in physical qubits and wall-clock attack time. Under the hardware assumptions and circuit implementations considered, the earliest crossover at which a Grover-based attack outperforms a single classical GPU occurs at a uniform search-space size of 59.5 bits. For a uniform search space of \(2^{20}\) candidates, the expected classical brute-force search time
on a single GPU is between
\(8.7\times10^{5}\) and \(5.6\times10^{7}\)
times shorter than the modelled full-depth
Grover runtimes. Applying our model to published query estimates for non-uniform password distributions does not overturn the classical runtime advantage in the scenarios considered. These findings demonstrate that Grover's theoretical reduction in search complexity does not necessarily translate into a practical advantage for password cracking, particularly at search-space sizes relevant to human-chosen passwords.


\end{abstract}

\section{Introduction}
\label{sec:intro}

Grover's algorithm reduces the query complexity of unstructured search from \(O(N)\) to \(O(\sqrt{N})\) for $N = 2^n$, where $n$ represents the logarithmic search-space
size in bits~\cite{Grover1996,NielsenChuang2010}. This reduction has significant implications for password security, as offline password guessing constitutes a search problem: an adversary in possession of a user's stored password hash and salt computes the hash of each candidate password with the salt and compares the result to the stored value. In this context, \(n\) denotes the base-2 logarithm of the number of candidates searched, rather than the actual guessing resistance of human-chosen passwords~\cite{Weir2010Metrics,Bonneau2012Guessing}.
 
Grover's algorithm enables a fundamentally different approach to searching this space. Instead of evaluating password guesses sequentially as in classical exhaustive search, a Grover-based attack repeatedly applies an oracle that identifies the input whose hash matches the target, followed by a diffusion step that increases the probability of measuring the correct input. As a result, the target can be found with $O(\sqrt{N})$ oracle queries rather than the $O(N)$ guesses required by classical exhaustive search. This quadratic speedup has prompted concerns regarding the security of password authentication~\cite{Preston2022GroverSoftware}, which depends on cryptographic primitives such as SHA-256, Argon2, and scrypt, in conjunction with salting and key stretching~\cite{Bellovin2023PasswordReplacement,NISTHashReview,Argon2Spec,Percival2009Scrypt}.
 
However, query complexity alone does not determine the time required for password cracking. Each Grover iteration necessitates implementing and executing the password-verification computation within a quantum oracle. Consequently, practical attacks are subject to additional constraints not reflected in query counts, including the circuit depth of the hash oracle, the overhead associated with quantum error correction, and the hardware resources required for execution~\cite{UKNCSC2024GroverAES,Amy2016SHA,RamosCalderer2021QuantumHash,Song2023Argon2}.
 
This paper examines the practical feasibility of Grover-based attacks on password hashing. Instead of focusing solely on query counts, it evaluates both the cost of implementing the quantum oracle and the resources required to operate the necessary hardware, under the assumption that the adversary has access to large-scale, fault-tolerant quantum computing systems~\cite{Gidney2021RSA2048}. Applying preimage search to password guessing introduces additional considerations: non-uniform password distributions, per-user salting, and computationally expensive password-hashing functions.
\newpage 
\noindent\textbf{Contributions.} The main contributions of this paper are as follows:\begin{itemize}[topsep=0pt]
\item Surveys published quantum circuit resource estimates and identifies three key factors that prevent direct comparison: differences in circuit scope, reported resource metrics, and optimisation assumptions (Section~\ref{sec:lit_review}).

\item Examines the translation of classical password-guessing strategies to the quantum context, including exhaustive search, dictionary attacks, and time--memory trade-offs, and analyses the implications of salting, state preparation, precomputation, and coherent memory requirements (Section~\ref{sec:attack-models}).

\item Develops a fault-tolerant resource model that translates Grover's query complexity into physical-qubit requirements and wall-clock attack times using published SHA-256 circuit estimates. The model is validated against published estimates by Amy et al. and compared against classical GPU performance (Sections~\ref{sec:model} and~\ref{sec:evaluation}).

\item Demonstrates that Grover's reduction in oracle queries does not necessarily translate into faster password cracking, even when exploiting non-uniform password distributions. Under the hardware assumptions considered, the computational cost of each iteration substantially offsets the theoretical advantage (Section~\ref{sec:evaluation}).

\item Identifies limitations in existing quantum circuit estimates for Argon2 and scrypt, which omit the memory-addressing operations necessary for comprehensive fault-tolerant resource estimation (Sections~\ref{sec:lit_review} and~\ref{sec:evaluation}).

\end{itemize}

\section{Quantum Computing Background}
\label{sec:quantum-background}
This section presents the quantum computing concepts necessary for understanding the attack models and resource estimates discussed in this paper.

\subsection{Quantum Computation and Circuit Resources}
 
Classical computers represent information using bits, each assigned a value of either 0 or 1. In contrast, quantum computers operate on quantum bits, or qubits. A qubit may exist in the state \(\ket{0}\), the state \(\ket{1}\), or a superposition of both~\cite{NielsenChuang2010}. Collections of qubits can encode superpositions of multiple classical values simultaneously; however, measurement yields only a single outcome. Each measurement outcome has an associated amplitude, and the squared magnitude of that amplitude determines the probability of observing it. Quantum algorithms manipulate these amplitudes to increase the likelihood of measuring desired outcomes.
 
Quantum computations use quantum gates that operate on qubits and are combined to form quantum circuits. The number of qubits a circuit requires defines its width. Gates acting on disjoint sets of qubits can be executed simultaneously, forming a single circuit layer, while gates that depend on outputs from previous operations must be placed in subsequent layers. The total number of sequential layers determines the circuit's depth. For a fixed circuit construction and gate execution
time, the depth establishes a lower bound on its
execution time.
 
The \(T\) gate is particularly significant for the resource estimates addressed in this paper, as it is combined with Clifford gates to form a universal gate set. Circuit resources are frequently quantified using \(T\)-count and \(T\)-depth. \(T\)-count refers to the total number of \(T\) gates in a circuit, while \(T\)-depth denotes the number of sequential layers containing \(T\) gates. Some studies alternatively report Toffoli counts or full circuit depth. The Toffoli gate, a three-qubit controlled operation commonly employed in reversible circuits, can be decomposed into simpler gates, including \(T\) gates. Full circuit depth measures the total sequential layers of operations in the circuit, whereas \(T\)-depth considers only those layers containing \(T\) gates.
 
The unitary operations used in coherent quantum computation are inherently reversible, so functions evaluated coherently within Grover's algorithm must be implemented reversibly~\cite{NielsenChuang2010}. This requirement is especially relevant for password hashing. Since a hash function is a many-to-one mapping and not reversible in the conventional sense, a quantum algorithm must represent it as a reversible circuit to retain enough information to reverse the computation.

\subsection{Grover's Algorithm}

Grover's algorithm achieves a quadratic reduction
in query complexity for unstructured search problems ~\cite{Grover1996}. In a search space of \(N\) possible values with a single marked solution, classical exhaustive search requires \(O(N)\) evaluations in the worst case, while Grover's algorithm reduces this to \(O(\sqrt{N})\) oracle queries.

The algorithm initialises a superposition over all possible inputs, then repeatedly applies two quantum operations. The first operation is an oracle \(U_f\), which marks the state corresponding to the correct solution by altering its phase. The second is a diffusion operator \(D\), which amplifies the marked state's amplitude relative to the others. A single Grover iteration is thus represented as
\[
G = D U_f.
\]
Figure~\ref{fig:grover-highlevel} in Appendix~\ref{appendix:circuits} provides the corresponding circuit diagram. Applying an appropriate number of iterations
increases the amplitude of the marked state,
thereby raising the probability that measurement
yields the target value. For a search space with a single marked solution, approximately
\[
N_{\mathrm{iter}} \approx \left\lfloor \frac{\pi}{4}\sqrt{N} \right\rfloor
\]
iterations are required to recover the target with high probability~\cite{Grover1996,NielsenChuang2010}.

The \(O(\sqrt{N})\) complexity characterises the number of required oracle queries but does not account for the computational cost of each query.

\subsection{Password Verification as a Quantum Oracle}

To apply Grover's algorithm to password cracking, an oracle \(U_f\) is required that identifies a preimage \(pw^\star\), meaning a password input that produces the known target hash. For a target hash \(y\) and public salt \(s\), the required password must satisfy
\[
h(pw\parallel s)=y.
\]
The oracle must determine whether a candidate password, when processed with the corresponding salt through the password-hashing computation, yields the stored target value.

In Grover search, the oracle computes the hash, marks candidate passwords whose hash matches the stored target, and subsequently uncomputes the hash. For a fixed public salt $s$, the reversible hash computation is represented as
\[
f_{h} : \ket{pw}\ket{0}
\mapsto \ket{pw}\ket{h(pw\parallel s)}.
\]
A comparison operation \(Z_{\mathrm{match}}\) marks those states where the computed value matches the target. The resulting oracle is
\[
U_f = f_h^\dagger \cdot Z_{\mathrm{match}} \cdot f_h.
\]
The hash circuit must be executed once to compute the hash and a second time in reverse to uncompute the temporary state. Consequently, each Grover iteration involves two executions of the reversible hash circuit. The computational cost is dominated by \(f_h\), as the marking operation is relatively minor in both depth and ancilla usage. Ancilla qubits are temporary working qubits employed during quantum computation~\cite{Amy2016SHA,RamosCalderer2021QuantumHash}.

\subsection{Fault-Tolerant Quantum Computing}

Current quantum computers are subject to physical errors and are incapable of executing quantum circuits at the scale required for large cryptanalytic attacks. Consequently, resource estimates for such attacks typically assume the use of fault-tolerant quantum computers, where quantum error correction protects computations from physical errors~\cite{Fowler2012SurfaceCodes,Gidney2021RSA2048}.

We distinguish between physical qubits, realised in hardware, and logical qubits, which are error-corrected and utilised by quantum algorithms. Each logical qubit is encoded with multiple physical qubits to detect and correct physical errors. The number of physical qubits required per logical qubit depends on the physical error rate and the specific quantum error-correction scheme employed.

The surface code is a widely studied quantum error-correction method. In surface-code architectures, logical information is distributed across multiple physical qubits, and errors are detected through repeated rounds of error-correction operations. The code distance \(d\) characterises the level of protection. Increasing the code distance lowers the probability that physical errors cause logical errors, but also raises the physical resource requirements. A surface-code cycle consists of one round of error-detection and correction operations; assumptions regarding cycle duration can translate fault-tolerant circuit requirements into execution time.

\(T\) gates are especially significant in fault-tolerant quantum computation due to their additional resource requirements. In surface-code architectures, \(T\) gates are typically implemented by consuming specially prepared quantum states called magic states, or \(T\)-states. These states must possess sufficiently low error rates and are commonly generated through magic-state distillation. Dedicated groups of logical qubits used for this purpose are known as distillation factories or distilleries. The rate at which these factories produce magic states can limit the execution speed of circuits containing numerous \(T\) gates~\cite{Amy2016SHA,Gidney2021RSA2048}.

The quantitative model in Section~\ref{sec:model} specifies the assumptions used in this paper to translate logical circuit resources into physical-qubit requirements and wall-clock execution time.

\section{Literature Review}
\label{sec:lit_review}
\subsection{Classical Password Guessing}
 Classical password cracking extends beyond exhaustive search, with attackers exploiting the non-uniform distribution of human-chosen passwords to prioritise likely guesses~\cite{murray2018exploring}. Traditional approaches combining dictionary attacks with word mangling rules remain widely used, as demonstrated by password-cracking tools such as Hashcat and John the Ripper~\cite{hashcat,jtr}. Subsequent research introduced Markov models~\cite{narayanan2005fast}, probabilistic context-free grammars~\cite{weir2009password}, neural networks~\cite{melicher2016fast}, and generative adversarial networks~\cite{hitaj2019passgan}. More recent approaches employ transformer-based models, including PassBERT~\cite{xu2023passbert} and PassGPT~\cite{rando2023passgpt}, to learn password distributions and improve guessing performance. These techniques reduce the number of guesses required to recover human-chosen passwords by prioritising high-probability candidates.

Grover's algorithm instead reduces the number of queries required to search a given candidate space. These approaches can be combined, but translating classical guessing strategies into quantum algorithms introduces additional implementation costs, as discussed in Section~\ref{sec:dictionary-attacks}.

\subsection{Quantum Password Guessing}

D\"{u}rmuth et al.~\cite{Durmuth2021QuantumPasswords} examine the use of Grover-based attacks on biased password distributions observed in practice, addressing both individual and large-scale guessing scenarios. Their results indicate that the quantum advantage in query complexity persists even in non-uniform password spaces. However, their analysis uses one hash evaluation as the unit cost and does not estimate fault-tolerant resources. For wall-clock time, they assume a hash evaluation takes one second in both classical and quantum settings. As a result, their work emphasises the search complexity of quantum password guessing rather than the physical resources required for each quantum hash evaluation.
 
Sobuj et al.~\cite{sobuj2026hybrid} introduce a hybrid classical–quantum password-search approach, in which classical filtering narrows a structured password space before Grover search is applied to the remaining candidates. Their work demonstrates the integration of password structure information with quantum search methods. The implementation uses a simplified equality-check oracle rather than a reversible version of a deployed password-hashing function and does not account for quantum error correction or fault-tolerant hardware costs.
 
Other research shifts focus from circuit optimisation to relaxing hardware assumptions. Dunkelman et al.~\cite{Dunkelman2024QuantumTMDTO} assume access to large-scale quantum-accessible classical memory. Bounceur~\cite{Bounceur2024DistributedGrover} divides the password into one segment searched with Grover's algorithm and another enumerated classically across distributed nodes, but does not model a hash oracle. Instead, the target is a known bitstring identified by a multi-controlled gate.
 
Taken together, these studies reveal a central distinction in the literature: some works analyse search strategies and their query complexity, while others estimate the circuit resources required for cryptographic computations. The following section addresses the latter perspective.

\subsection{Quantum Implementations of Hash and Password-Hashing Functions}
 
Published resource estimates differ substantially in their underlying assumptions. Amy et al.~\cite{Amy2016SHA} present an optimised SHA-256 circuit that serves as a primary reference. Preston~\cite{Preston2022GroverSoftware} implements MD5, SHA-1, SHA-2, and SHA-3 in Q\#, without incorporating error correction. Ramos-Calderer et al.~\cite{RamosCalderer2021QuantumHash} analyse scaled-down BLAKE2 and ChaCha20 circuits and extrapolate their results to realistic parameters.
 
Recent studies have also investigated primitives used in memory-hard password-hashing functions. Song et al.~\cite{Song2023Argon2} construct the BLAKE2b compression function for Argon2, while Song and Seo~\cite{SongSeo2024Scrypt} address the SHA-256 and Salsa20/8 primitives for scrypt. In both cases, the circuits implement only the underlying primitive and omit the memory-addressing phase responsible for memory hardness. Therefore, these estimates do not represent complete quantum implementations of Argon2 or scrypt. Argon2's memory-filling compression function differs from BLAKE2b's original design by modifying the BLAKE2b round function with \(32\times32\)-bit multiplications, and BLAKE2b is used only for initial and final hashing~\cite{Argon2Spec}. At OWASP's minimum parameters, a single Argon2id evaluation (19 MiB, two passes) invokes its compression function about \(3.9\times10^{4}\) times, while one scrypt evaluation (\(N=2^{17}\), \(r=8\)) calls Salsa20/8 \(2^{22}\approx4.2\times10^{6}\) times~\cite{OWASPPasswordStorage}. To the best of our knowledge, No quantum circuit for bcrypt~\cite{Provos1999bcrypt} has been published to date. Because bcrypt's S-boxes are rewritten using the password, both their contents and access indices may
depend coherently on the password, requiring
reversible access to quantum data. Implementing this through quantum random-access quantum memory (QRAQM) would constitute a stronger architectural assumption than the QACM model excluded in Section~\ref{sec:threat-model}.
 
Reported resource requirements are not inherent to the hash functions themselves; rather, circuit design involves a trade-off between width and depth. Lee et al.~\cite{Lee2023SHA256} illustrate this by presenting four SHA-256 constructions, where increasing circuit width reduces the \(T\)-depth from \(43{,}510\) at \(768\) qubits to \(4{,}936\) at \(962\) qubits, nearly a ninefold reduction in depth for a 25\% increase in qubits. Jang et al.~\cite{Jang2025SHA23} achieve a Toffoli depth of \(1{,}332\) at \(5{,}715\) qubits by restructuring arithmetic with a multi-operand carry-save adder to minimise sequential operations, rather than only trading qubits for depth. Thus, resource estimates depend as much on the optimisation objective as on the function implemented, and a depth figure is meaningful only when paired with its corresponding width. Table~\ref{tab:grover-cost-summary} summarises the reported resources.

\subsection{Comparing Published Quantum Resource Estimates}
\label{sec:comparing}
 
The estimates in Table~\ref{tab:grover-cost-summary} cannot be directly compared as published, for three primary reasons.
 
First, the estimates differ in scope. Amy et al. and Preston both report circuit depths for SHA-256, but Preston's figure covers a full Grover attack over a \(2^{16}\) search space, requiring 201 iterations and 402 hash evaluations. When normalised, this yields about \(9.7\times10^4\) per evaluation, compared to Amy et al.'s \(8.31\times10^5\), which reverses the apparent ranking.
 
Second, the studies report different resource metrics and adopt varying optimisation assumptions. Song et al. provide Toffoli counts, while others report \(T\)-counts, and Lee et al. present \(T\)-depth and Toffoli depth but omit full depth. Although a standard exact decomposition of a Toffoli gate uses seven \(T\) gates, there is no fixed conversion between optimised circuits because \(T\)-gate cancellation between adjacent Toffoli gates reduces the total count~\cite{Amy2016SHA,Lee2023SHA256}. A similar issue arises for depth: Toffoli depth converts to \(T\)-depth only under a specific decomposition, and published circuits assume different decompositions. Amy et al. use a \(T\)-depth-3 Toffoli, while Jang et al. use a \(T\)-depth-4 version. Additionally, gate counts cannot be directly compared with depths, as depth depends on the assumed degree of parallelism.
 
The trade-off extends beyond width and depth. Amy et al.'s optimisation reduces SHA-256 \(T\)-depth from \(1.72\times10^{5}\) to \(7.04\times10^{4}\), while increasing full depth from \(5.29\times10^{5}\) to \(8.31\times10^{5}\). The metric determining execution time is architecture-dependent: Amy et al. base their cycle count on \(T\)-depth, assuming magic-state production is the bottleneck, while NIST's MAXDEPTH criterion~\cite{NIST2016PQCCall} and the gate-count-times-depth cost used by Jang et al.~\cite{Jang2025SHA23} are based on full depth. Therefore, a circuit described as optimised is optimised for a specific resource measure, and its ranking may change under a different metric.
 
Third, published metrics are sometimes internally inconsistent. Song and Seo report, for both circuits, a \(T\)-depth that exceeds the full circuit depth, which is not possible by definition. Their depth–width cost figures, calculated as \(T\)-depth multiplied by qubit count, clarify their intent: the quoted \(1.1\times2^{31}\) for SHA-256 matches only the value in their full-depth column, while the quoted \(1.28\times2^{26}\) for Salsa20/8 corresponds to the value in their \(T\)-depth column. Thus, the SHA-256 row's two depth entries appear to be transposed, which restores consistency with both the definition and the cost figure, and Salsa20/8's \(T\)-depth is taken as printed.

\subsection{Limitations of Existing Password-Cracking Estimates}
 
The impact of neglecting circuit-level resources is apparent in the literature. Preston's example considers recovering a twelve-character password from its SHA-256 hash and concludes that Grover's algorithm reduces an exhaustive search lasting approximately \(2.5\times10^{12}\) years for all \(2^{96}\) candidates to a few days, assuming one billion operations per second~\cite{Preston2022GroverSoftware}. This calculation treats one Grover iteration as a single operation. However, Preston's own measurements show that a single iteration has a gate depth of nearly \(1.9\times10^{5}\). Incorporating this measurement, while still assuming a gate layer every nanosecond and no error correction, yields an estimated runtime of about \(1.7\times10^{3}\) years. The corrected measurement is provided in the same paper.
 
Broader resource studies underscore the scale of the challenge. Jaques et al.~\cite{Jaques2020GroverAES} and the UK National Cyber Security Centre~\cite{UKNCSC2024GroverAES} find that surface-code overhead and circuit depth make Grover attacks on AES-128 impractical, while Bernstein~\cite{Bernstein2009SHARCS} reaches a similar conclusion for quantum hash-collision search when hardware costs are included. These results highlight the gap between theoretical asymptotic speedup and practical execution, yet none of these studies addresses salted password hashing.


\begin{table}[!htbp]
\centering
\caption{Published quantum resource estimates for hash circuits used as Grover oracles. Dashes
mark quantities not reported, except Song and Seo's Salsa20/8 full depth, which
is omitted as inconsistent with their $T$-depth. Song and Seo's SHA-256 $T$-depth and full depth are shown transposed relative to their table (Section~\ref{sec:comparing}).}
\label{tab:grover-cost-summary}
\resizebox{\textwidth}{!}{%
\begin{tabular}{|>{\raggedright\arraybackslash}p{2.0cm}|>{\raggedright\arraybackslash}p{2.3cm}|>{\raggedright\arraybackslash}p{1.5cm}|>{\raggedright\arraybackslash}p{2.1cm}|>{\raggedright\arraybackslash}p{1.8cm}|>{\raggedright\arraybackslash}p{1.8cm}|>{\raggedright\arraybackslash}p{4.6cm}|}
\hline
\textbf{Ref.} & \textbf{Target} & \textbf{Qubits} & \textbf{Gate count} &
\textbf{$T$-depth} & \textbf{Full depth} & \textbf{Scope} \\
\hline
Amy~\cite{Amy2016SHA} & SHA-256 & $2{,}402$ & $2.29\times10^{5}$ $T$
& $7.04\times10^{4}$ & $8.31\times10^{5}$
& Hash circuit only, fault-tolerant cost given separately \\
\hline
Jang~\cite{Jang2025SHA23} & SHA-256 & $5{,}715$ & $4.95\times10^{5}$ $T$
& $5.33\times10^{3}$ & $1.28\times10^{4}$
& Hash circuit only, $T$-depth derived from Toffoli depth $1{,}332$ \\
\hline
Lee~\cite{Lee2023SHA256} & SHA-256
& $768$ \newline $797$ \newline $927$ \newline $962$ & ---
& $4.35\times10^{4}$ \newline $1.61\times10^{4}$ \newline $7.30\times10^{3}$
\newline $4.94\times10^{3}$ & ---
& Hash circuit only \\
\hline
Preston~\cite{Preston2022GroverSoftware} & SHA-256
& $2{,}593$ & --- & --- & $3.90\times10^{7}$
& Whole attack over $2^{16}$, no error correction \\
\hline
Song~\cite{Song2023Argon2} & BLAKE2b & $1{,}090$ & $6.67\times10^{6}$ \newline Toffoli
& --- & $6.92\times10^{6}$
& Partial Argon2 implementation, including BLAKE2b
and final-stage operations; memory-filling phase omitted \\
\hline
Song \& Seo~\cite{SongSeo2024Scrypt} & SHA-256 \newline Salsa20/8 & $17{,}100$ \newline $1{,}040$
& $4.05\times10^{5}$ $T$\newline $1.16\times10^{5}$ $T$
& $1.38\times10^{5}$\newline $8.30\times10^{4}$
& $2.92\times10^{5}$ \newline ---
& scrypt's SHA-256 and Salsa20/8 only, SMix not implemented \\
\hline
Ramos-\newline Calderer~\cite{RamosCalderer2021QuantumHash} & BLAKE2 \newline ChaCha20
& $2{,}053$ \newline $517$
& $1.57\times10^{5}$ Toffoli \newline $4.37\times10^{4}$ Toffoli
& --- & $6.46\times10^{4}$ \newline $1.99\times10^{4}$
& Compression function and single permutation call only, per Grover iteration\\
\hline
\end{tabular}%
}
\end{table}
\newpage
\section{Quantum Password Attack Models}
\label{sec:attack-models}

This section introduces quantum versions of classical password-guessing attacks, such as brute-force preimage search, dictionary attacks, and quantum time–memory trade-offs (TMTO)~\cite{MorrisThompson1979PasswordSecurity,Dunkelman2024QuantumTMDTO}. We consider offline password guessing following the disclosure of a password database containing stored hashes and their corresponding public, per-user salts. The attacker knows the hashing procedure and can test candidates without online rate limits. Our primary quantitative model considers single-target preimage search. Single-target and large-scale attacks exploiting non-uniform password distributions are considered separately through idealised query-cost comparisons in Section~\ref{sec:evaluation-dictionary}.

For the uniform-search model, $n=\log_2 N$ denotes the logarithm of the candidate search-space size, rather than the entropy or practical guessability of a human-chosen password. Non-uniform password distributions are considered through dictionary attacks in Section~\ref{sec:dictionary-attacks}. Per-user salts prevent the reuse of precomputed hash values across accounts, although the same password candidates can still be tested against each account independently. Complete oracle circuits are shown in Figures~\ref{fig:grover-internal} and~\ref{fig:comparator-Zmatch} in Appendix~\ref{appendix:circuits}. 

\subsection{Quantum Threat Models}
\label{sec:threat-model}

This analysis assumes an attacker with a fault-tolerant quantum computer using surface-code error correction, and enough logical qubits and circuit depth to run reversible hash circuits. These assumptions align with recent quantum cryptanalytic benchmarks~\cite{Amy2016SHA,UKNCSC2024GroverAES}. Fully general quantum random-access memory (QRAM)~\cite{Giovannetti2008QRAM} is not considered. Dunkelman et al.'s attack, which uses the weaker quantum-accessible classical memory (QACM) model, is also excluded for the architectural reasons discussed in Section~\ref{sec:tmto-attacks}.

Salting and key stretching both increase the cost of password guessing, but through distinct mechanisms. Key stretching uniformly slows brute-force and dictionary attacks. Unique per-user salts prevent reuse of precomputed hash data across accounts, undermining the advantage of TMTO attacks and forcing single-target dictionary attacks to repeat hash evaluations for each account~\cite{Durmuth2021QuantumPasswords}. Brute-force search, while computationally expensive, requires no precomputation or knowledge of the password distribution and thus serves as the primary quantum benchmark in this study. The results are directly applicable to randomly generated passwords, whereas human-chosen passwords are addressed through dictionary attacks (Section~\ref{sec:dictionary-attacks}).
The uniform-search model assumes that the target
password is contained in the candidate space and
that there is a single marked candidate.





\subsection{Case 1: Brute Force (Preimage Search)}
\label{sec:bruteforce}

The primary quantum password-cracking method is Grover-based preimage search, where the attacker seeks $pw^\star\in\{0,1\}^n$ such that $h(pw\parallel s)=y$. The salt can be supplied as a fixed classical input
or compiled into the circuit as a known constant,
allowing the same general circuit construction to
be used for each target. However, the search remains computationally expensive and cannot be shared across accounts.

Grover’s algorithm reduces the query count from $O(2^n)$ to
\[
N_{\mathrm{iter}}\approx\bigl\lfloor(\pi/4)\sqrt{2^n}\bigr\rfloor,
\]
although each query remains computationally expensive. Unlike classical brute-force methods, which scale linearly with additional hardware, Grover’s algorithm is inherently serial within a single instance, as each iteration must act coherently on the global quantum state. Zalka demonstrated that distributing the search across $k$ processors reduces running time only as $O(\sqrt{N/k})$, in contrast to the $O(N/k)$ scaling available to classical attackers~\cite{Zalka1999OptimalGrover}. Thus, quantum parallelism provides a less favourable scaling with the number of processors. Distributed-Grover proposals are subject to this limitation. Bounceur’s segmentation~\cite{Bounceur2024DistributedGrover} corresponds directly to Zalka’s partition and does not provide a complexity analysis that circumvents this bound.

With surface-code error correction (Section~\ref{sec:quantum-background}), each iteration must be executed on logical qubits, each requiring thousands of physical qubits,
depending on the code distance and total
space-time volume of the computation ~\cite{Fowler2012SurfaceCodes,Amy2016SHA}. Section~\ref{sec:model} provides a quantitative analysis of these results.

\subsection{Case 2: Dictionary Attacks}
\label{sec:dictionary-attacks}
Quantum dictionary attacks seek to exploit the non-uniform distribution of human-chosen passwords by prioritising likely candidates. Using Grover's algorithm, there are two ways to leverage this: either by partitioning the search space into high- and low-probability subspaces or by preparing a probability-weighted superposition.

\subsubsection{Ranked-Probability Partitioning}
D\"{u}rmuth et al.~\cite{Durmuth2021QuantumPasswords} showed that partitioning the search space by likelihood reduces the expected number of oracle queries. However, they do not quantify the overhead required to encode the dictionary.

In an index-based implementation, an additional index register of
$k=\lceil\log_2 M\rceil$ qubits is required for a
dictionary containing $M$ passwords. A reversible mapping
entangles the index register with the corresponding
password candidates,
\[
U_{\mathcal D}\ket{i}\ket{0}
=\ket{i}\ket{pw_i}.
\]
The dictionary oracle therefore becomes
\begin{equation}
U_f=U_{\mathcal D}^{\dagger}
f_h^{\dagger} Z_{\mathrm{match}}
f_h U_{\mathcal D}.
\end{equation}

\begin{figure}[h]
\centering
\begin{quantikz}[row sep=0.5cm, column sep=0.45cm]
\lstick{\textbf{Dictionary index register} $\ket{0}^{\mathrm{idx}}$}
    & \gate[wires=2]{U_{\mathcal D}}
    & \qw
    & \qw
    & \qw
    & \gate[wires=2]{U_{\mathcal D}^{\dagger}}
    & \qw \\
\lstick{\textbf{Password search register} $\ket{0}^{\otimes b}$}
    & \ghost{U_{\mathcal D}}
    & \gate[wires=2]{f_h}
    & \qw
    & \gate[wires=2]{f_h^\dagger}
    & \ghost{U_{\mathcal D}^{\dagger}}
    & \qw \\
\lstick{\textbf{Oracle workspace} $\ket{0}^{\otimes w}$}
    & \qw
    & \ghost{f_h}
    & \gate[wires=2]{Z_{\mathrm{match}}}
    & \ghost{f_h^\dagger}
    & \qw
    & \qw \\
\lstick{\textbf{Oracle ancilla qubit} $\ket{-}$}
    & \qw
    & \qw
    & \ghost{Z_{\mathrm{match}}}
    & \qw
    & \qw
    & \qw
\end{quantikz}
\caption{Dictionary oracle $U_f$ for quantum password guessing. The $k$-qubit index register addresses a dictionary of $m$ passwords, while the $b$-qubit search register stores the corresponding password candidate. The reversible lookup $U_{\mathcal D}$ maps each index to its password, after which $f_h$ computes the hash using a $w$-qubit workspace. The comparator $Z_{\mathrm{match}}$ marks matching candidates through the ancilla $\ket{-}$. Finally, $f_h^\dagger$ and $U_{\mathcal D}^\dagger$ uncompute the hash and password lookup, leaving the phase marking on the index register. The index register is assumed to have been prepared in
the appropriate superposition $\ket{\psi_{\mathrm{idx}}}$.
Initial state preparation and diffusion are omitted.}
\label{fig:dictionary-oracle}
\end{figure}
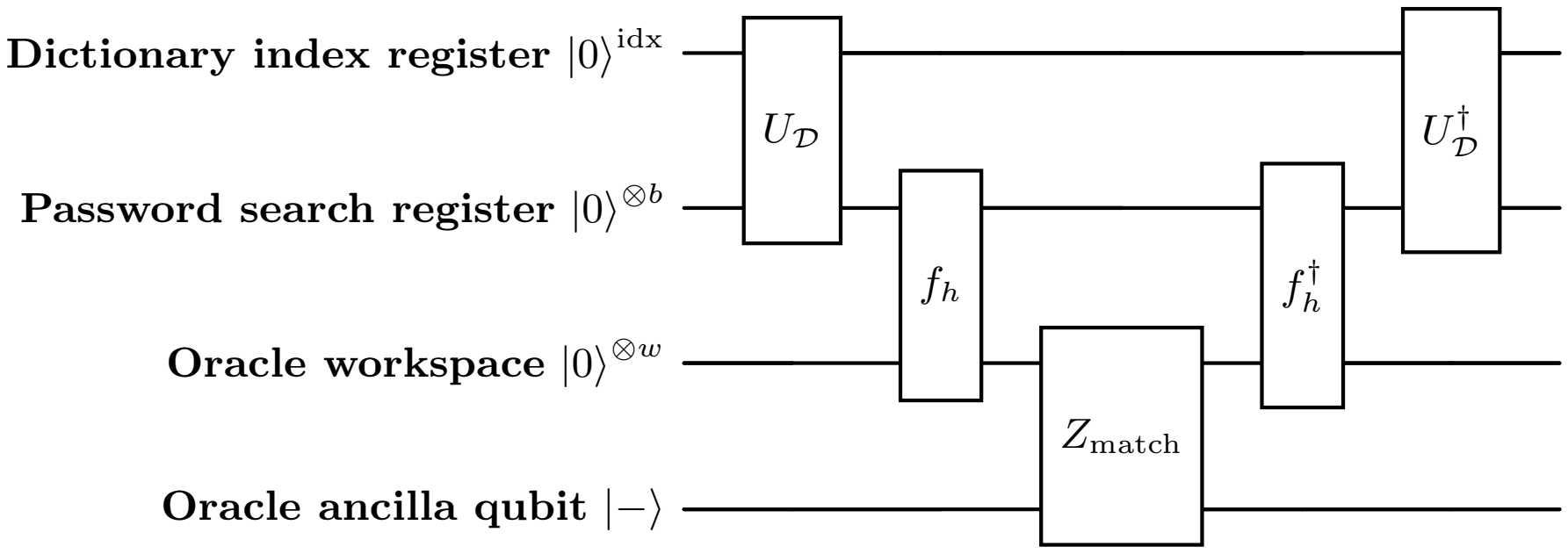

The corresponding circuit is shown in
Fig.~\ref{fig:dictionary-oracle}.

This allows the phase flip to remain on the index register
after uncomputation, where the diffusion operator acts,
meaning $O(\sqrt{M})$ oracle queries are required to search
the partition. This reduction comes at the cost of additional
logical qubits and the gates required for $U_{\mathcal D}$.
The QROM construction of Babbush et al.~\cite{Babbush2018QROM}
requires $4(m-1)$ $T$ gates per lookup, with $O(m)$
$T$-depth for the serial implementation. The mapping and
its inverse therefore contribute $8(m-1)$ $T$ gates and
$O(m)$ additional $T$-depth per iteration.
Structured dictionaries may have more efficient implementations.

A partition may not contain the target password, so
the measured candidate must be verified before moving
to the next partition. Additional searches may be required to distinguish
an unsuccessful measurement from the absence
of a marked candidate with high confidence.

\subsubsection{Probability-Weighted Amplitude Amplification}
The advantage of preparing a probability-weighted
initial state is that a target with probability $p_i$
requires $O(1/\sqrt{p_i})$ amplification iterations,
compared to $O(\sqrt{m})$ for a uniform dictionary. The reduction
in queries therefore benefits candidates with $p_i>1/m$,
although the required number of iterations is generally
unknown before the search.
This requires preparing the initial state

\[
\ket{\psi_{\mathcal D}}
=\sum_{i=1}^{m}\sqrt{p_i}\ket{pw_i},
\]

using a state-preparation unitary $A_{\mathcal D}$
such that $A_{\mathcal D}\ket{0}=\ket{\psi_{\mathcal D}}$,
where $p_i$ is the normalised probability of entry $i$. The diffusion operator must therefore reflect
about this state,
\[
D_{\mathcal D}=A_{\mathcal D}
(2\ket{0}\bra{0}-I)A_{\mathcal D}^{\dagger}.
\]

$A_{\mathcal D}$ and $A_{\mathcal D}^{\dagger}$
are required in each iteration. The state can be
prepared directly in the binary representation
of the passwords. 
For $M$ passwords of $b$ bits, the sparse-state
preparation construction of Zhang and
Yuan~\cite{Zhang2024QuantumAccess} requires
$O(m[b\log m+\log(1/\epsilon)])$ Clifford+$T$
gates, with circuit depth
$\widetilde{O}(m\log m\log(b/\epsilon))$
using $O(b)$ ancilla qubits, where $\epsilon$
is the preparation accuracy. Greater
parallelisation can reduce the depth at the
cost of additional qubits.

\subsection{Case 3: Time–Memory Trade-Offs (Rainbow Tables)}
\label{sec:tmto-attacks}

Quantum TMTO attacks generalise classical rainbow tables to the quantum context. Dunkelman et al.~\cite{Dunkelman2024QuantumTMDTO} analyse these attacks within the QACM model, establishing the relation $T^{4/3}M_{\rm mem}^{2}D^{2}=N^{2}$, where $T$ denotes quantum runtime, $M_{\rm mem}$ is memory size, $N$ is the search space, and $D$ is the number of target values that the attacker is willing to invert. While Grover’s algorithm is optimal for unstructured preimage search~\cite{Bennett1997Limitations}, this bound assumes no preprocessing. If $M_{\rm mem}>(N/D)^{2/3}$, the above relation can outperform standard Grover search in online settings.
Salting undermines TMTO attacks in two fundamental ways. First, it reduces $D$ to one: although a password database contains many hashes, each corresponds to a distinct salted input, so they are not $D$ values of a common function and the data dimension is unavailable. This leaves only the least favourable case, $M_{\rm mem}>N^{2/3}$, which for $n=64$ requires approximately $7.0\times10^{12}$ coherently addressable entries, a scale unattainable by current architectures~\cite{Kerenidis2016QRAM,Park2023QRAMScalability,JaquesRattew2023QRAM}. Second, unique per-user salts prevent the reuse
of precomputed tables across independently
salted accounts, undermining the principal
advantage of preprocessing. Dunkelman et al. observe that their tables are classical and require $\Theta(N)$ operations to construct; with salting, building a table requires about $N=2^{64}$ hash evaluations, which is twice the $2^{63}$ expected candidates for a classical attack on that account, making preprocessing more expensive than the classical attack itself. Additionally, the oracle must encode memory access and chain traversal reversibly, further increasing $T$-counts beyond those of the brute-force circuit. This scenario is included only as a boundary condition and is excluded from the cost model.

\begin{table}[!htbp]
\small
\centering
\caption{Comparison of quantum password guessing models under salted, fault-tolerant assumptions. The comparison is restricted to single-target attacks
under the assumptions of Section~\ref{sec:threat-model}.}
\label{tab:attackcompare}
\begin{tabular}{|>{\raggedright\arraybackslash}p{2.3cm}|
>{\raggedright\arraybackslash}p{3.1cm}|
>{\raggedright\arraybackslash}p{3.1cm}|
>{\raggedright\arraybackslash}p{3.1cm}|}
\hline
\textbf{Metric} & \textbf{Brute Force (Preimage)} & \textbf{Dictionary Attack} & \textbf{TMTO (Rainbow Tables)} \\
\hline
Oracle complexity
& Moderate, reversible hash and comparator
&  Reversible dictionary lookup or state-preparation overhead in every iteration

& Very high, coherent memory access and chain logic \\
\hline
Instantiation and reuse
& Per target; no reuse (salt-specific)
& Hash oracle per target; dictionary encoding reusable
& Per target, plus preprocessing; no reuse \\
\hline
Query/cost relation
& $O(\sqrt{N})$ queries
& $O(\sqrt{m})$ uniform, $O(1/\sqrt{p_i})$ non-uniform
& $T^{4/3}M_{\rm mem}^{2}D^{2}=N^{2}$ in the QACM model \\
\hline
Feasibility on fault-tolerant hardware
& Executable in principle; single-GPU crossovers
occur at approximately 60--72 bits (full depth)
and 76--84 bits (magic-state-limited;
Sect.~\ref{sec:evaluation})
& Model-dependent, state preparation may dominate
& Requires QACM at an unrealised scale \\
\hline
Included in cost model
& \textbf{Yes}
& \textbf{No}: idealised query costs compared in Sect.~\ref{sec:evaluation}

& \textbf{No} (see Sect.~\ref{sec:tmto-attacks}) \\
\hline
\end{tabular}
\end{table}

\section{Quantitative Modelling}
\label{sec:model}

We give a generalised cost model extending Grover's quadratic
speedup to a fault-tolerant quantum architecture. The results
are presented in Table~\ref{tab:cost-summary}.

The assumptions are chosen to provide reproducible and deliberately optimistic estimates of quantum attack time. Where implementation overheads cannot be reliably quantified, they are excluded to avoid speculative estimates. The model uses published circuit and error-correction resource estimates to establish a consistent basis for comparison with classical hardware. It is parameterised so that improvements in circuit design, error correction, and hardware performance can be incorporated as more accurate estimates become available.

{\setlength{\fboxsep}{8pt}%
\noindent\fbox{%
    \parbox{0.94\textwidth}{%
\small\setlength{\abovedisplayskip}{2pt}\setlength{\belowdisplayskip}{2pt}%
\textbf{Grover Attack Model:}
\begin{align*}
C_{\text{oracle}} &=
\begin{cases}
2\,D(h), & \text{full-depth model}\\[2pt]
2\,D_T(h)\,\sigma_{\mathrm{dist}}, & \text{magic-state-limited model}
\end{cases}\\[2pt]
N_{\mathrm{iter}} &= \bigl\lfloor \tfrac{\pi}{4} \sqrt{N} \bigr\rfloor,
\quad
T_Q = N_{\mathrm{iter}}\,C_{\text{oracle}}\,\tau,
\quad
G_{\text{total}} = 2\,G_T(h)\,N_{\mathrm{iter}}\\[2pt]
V &= Q(h)\,N_{\mathrm{iter}}\,C_{\text{oracle}},
\quad
\varepsilon(d) = 0.1\,(100p)^{(d+1)/2}\\[2pt]
d &= \min\bigl\{\,d\ \text{odd} \;:\; V\,\varepsilon(d) \le 1 \,\bigr\}\\[2pt]
\sigma_{\mathrm{dist}} &= 10\textstyle\sum_{i=1}^{L} d_i,
\quad
A_i = 16\cdot 15^{\,i-1}\cdot 2(d_i+1)^{2}\\[2pt]
A_{\mathrm{dist}} &= A_L,
\quad
\phi =
\begin{cases}
1, & L=1,\\
\lfloor A_L/A_{L-1}\rfloor, & L>1.
\end{cases}\\[2pt]
n_{\mathrm{dist}} &=
\begin{cases}
\bigl\lceil G_T(h)\,\sigma_{\mathrm{dist}} / \bigl(\phi\,D(h)\bigr) \bigr\rceil, & \text{full-depth model}\\[2pt]
\bigl\lceil G_T(h) / \bigl(\phi\,D_T(h)\bigr) \bigr\rceil, & \text{magic-state-limited model}
\end{cases}\\[2pt]
Q_{\text{phys}} &= 2(d+1)^{2}\,Q(h) \;+\; n_{\mathrm{dist}}\,A_{\mathrm{dist}}
\end{align*}
 
\setlength{\topsep}{1pt}\setlength{\leftmargini}{1.2em}%
\begin{minipage}[t]{0.40\linewidth}
\small\raggedright\textit{Inputs}
\begin{itemize}\setlength{\itemsep}{0pt}\setlength{\parsep}{0pt}
    \item $n$: Effective search entropy in bits, $N=2^n$
    \item $\tau$: Surface-code cycle time
    \item $p$, $p_{\rm in}$: Physical and injection error rates, $p_{\rm in}=10p$
    \item $Q(h)$: Logical qubits per hash circuit
    \item $D(h)$, $D_T(h)$: Full depth and $T$-depth
    \item $G_T(h)$: $T$ gates per hash evaluation
\end{itemize}
\end{minipage}%
\hfill
\begin{minipage}[t]{0.56\linewidth}
\small\raggedright\textit{Derived}
\begin{itemize}\setlength{\itemsep}{0pt}\setlength{\parsep}{0pt}
    \item $N_{\mathrm{iter}}$, $C_{\text{oracle}}$: Grover iterations, modelled hash-computation cycles per iteration
    \item $V$, $d$, $\varepsilon(d)$: Data volume (qubit-cycles), code distance, error per patch per cycle
    \item $d_1,\dots,d_L$: Distillation layer distances, top to bottom (Algorithm~4 of~\cite{Amy2016SHA}, $p_{\rm out}=1/G_{\text{total}}$)
    \item $\sigma_{\mathrm{dist}}$, $A_{\mathrm{dist}}$, $\phi$: Cycles per round, distillery footprint, states per round ($\phi=1$ if $L=1$)
    \item $n_{\mathrm{dist}}$, $Q_{\text{phys}}$: Distilleries, physical qubits
    \item $T_Q$, $G_{\text{total}}$: Runtime, total $T$ gates
\end{itemize}
\end{minipage}
}}}

\noindent\textbf{Assumptions and Limitations:}
\begin{itemize}
\item The SHA-256 estimates assume a single-block
computation, with the password, salt and padding
fitting within one 512-bit block. Longer inputs
may require additional compression-function
evaluations, increasing the oracle cost.
\item The full-depth model charges one surface-code cycle per
circuit layer and assumes that $T$-states are always available
on demand, providing a very optimistic runtime estimate.
Amy et al. assign two cycles per logical CNOT and $d$ cycles
per Hadamard, where $d$ is the surface-code distance.
They also identify magic-state distillation as the dominant
timing constraint for SHA-256~\cite{Amy2016SHA}.
The magic-state-limited model accounts for this by assuming
one distillation interval per $T$ layer, with intervening
Clifford gates completed within that interval.
Both models make optimistic assumptions about execution
time and parallelism, which could shift the crossover
point to higher password entropies.

\item Distillation follows Amy et al.'s concatenated 15-to-1 scheme, including
their pipelining estimate $\phi$ and injection error $p_{\rm in}=10p$.
Newer methods can reduce distillation overheads
~\cite{Litinski2019Magic,Gidney2024Cultivation},
potentially reducing physical-qubit requirements and shifting the magic-state-limited crossover to lower password entropies.
The full-depth runtimes are unaffected by this choice.
\item Distillery requirements are estimated from the average
$T$-state consumption rate. Variations in consumption between
circuit layers and the additional storage and routing required
to supply magic states on demand are not modelled.
\item Distilleries are protected by their own code distances,
so only the circuit's $Q(h)$ qubits contribute to the
space-time volume $V$ used to determine $d$.

\item Feed-forward latency (a $10\,\mu\mathrm{s}$ reaction time per $T$
layer~\cite{Gidney2021RSA2048}) as well as routing and SWAP overhead are excluded from
$T_Q$. For Amy et al.'s circuit, the reaction limit (1.41 s per iteration)
remains below the full-depth runtime (1.66 s). For Jang et al.'s circuit, the reaction limit is four
times higher (107 ms compared to 25.6 ms) and would increase its crossover in
Table~\ref{tab:crossover} from 59.5 bits to approximately 63.6 bits.
Routing and swap overheads could shift the crossover further upwards.

\item We do not model QRAM, parallel Grover searches
across multiple quantum processors, or compilation
latency. Quantum search parallelisation could lower
the crossover at additional hardware cost, while
compilation latency would increase total attack time.


\item Only surface codes are modelled; quantum LDPC codes promise lower qubit
overheads~\cite{Bravyi2024LDPC}. But lower qubit requirements alone do not imply lower runtimes. 
\item Rounding $N_{\mathrm{iter}}$ costs only $O(1/N)$ in success probability.
However, the budgets $V\varepsilon(d)\le1$ and
$p_{\rm out}=1/G_{\text{total}}$ each permit up to
one expected failure per run. Assuming independent
rare errors and saturation of both budgets, the
probability of an error-free run is approximately
$e^{-2}\approx14\%$. Repetitions are not accounted
for in $T_Q$ and would shift the crossover to
larger search spaces. 

\item The brute-force diffusion operator and comparator are excluded from $C_{\text{oracle}}$
and $G_{\text{total}}$; for $n=64$, these components contribute less than 1\% to the $T$-count, but nevertheless would increase the total runtime if modelled.

\end{itemize}

We instantiate the model using published parameter estimates for Amy et al.'s SHA-256 circuit
\(\bigl(Q(h)=2{,}402,\;D(h)=8.31\times10^{5},\;D_T(h)=7.04\times10^{4},\;
G_T(h)=2.29\times10^{5}\bigr)\)~\cite{Amy2016SHA},
Jang et al.'s depth-optimised alternative implementation
\(\bigl(Q(h)=5{,}715,\;D(h)=1.28\times10^{4},\;D_T(h)=5.33\times10^{3},\;
G_T(h)=4.95\times10^{5}\bigr)\)~\cite{Jang2025SHA23},
and the partial Argon2 implementation reported by Song
\(\bigl(Q(h)=1{,}090,\;D(h)=6.92\times10^{6},\;G_T(h)=4.67\times10^{7}\bigr)\)~\cite{Song2023Argon2}.
Jang et al. design their circuit for collision search; however,
the reversible SHA-256 computation can also be used to construct
a preimage-search oracle. Only the hash circuit parameters are
used, rather than their collision-attack costs. Song et al.'s
Toffoli count is converted using seven $T$ gates per Toffoli as an upper bound
(Section~\ref{sec:lit_review}). Their circuit implements only the compression function
and counts each Toffoli as a single layer of depth, but does not publish
$T$-depth. Therefore, its estimated runtimes represent optimistic estimates for the implemented primitive rather than a resource estimate for the complete Argon2 computation. Its
$G_{\text{total}}$ and $Q_{\text{phys}}$, which are based on an upper-bound $T$-count, are
not considered lower bounds.
We set the surface-code cycle time $\tau=1\,\mu\mathrm{s}$,
physical error rate $p=10^{-3}$, and $2(d+1)^2$ physical qubits per logical
qubit, following Gidney and Eker{\aa}~\cite{Gidney2021RSA2048}. These are
modelling choices rather than universal conventions, and Amy et al.\ instead
use a $200\,\mathrm{ns}$ cycle time.
Distillation can dominate $Q_\text{phys}$ when the
required magic-state production rate is high relative
to the physical-qubit requirements of the data register. For Jang et al.'s circuit and the BLAKE2b core, the physical-qubit requirements of the distilleries exceed those of the data register by factors of 69 to 460 (noting that the BLAKE2b ratios are overstated due to its upper-bound $T$-count), compared to a factor of at most seven for Amy et al.'s implementation. As a regression check, we substitute Amy et al.'s parameters ($p=10^{-5}$, $p_{\rm in}=10^{-4}$,
and $2.5\times1.25\times d^{2}$ physical qubits per logical qubit), which reproduces
their reported distillation distances of 33, 13, and 7, their 530-cycle distillation
round, and their $5.54\times10^{5}$-qubit distillery to within 1\%, as well as their
$2^{153.8}$ surface-code cycles for a complete $256$-bit preimage search.

\begin{table}[!htbp]
\centering

\caption{Grover attack costs for each circuit: SHA-256 rows use Amy et al.'s circuit unless marked Jang, and BLAKE2b rows Song et al.'s core of Argon2. Subscripts fd and msl denote the full-depth and magic-state-limited models, \(Q_{\rm phys}\) is for the full-depth model. Dashes mark the magic-state-limited model for the BLAKE2b core of Argon2, for which Song et al.\ publish no \(T\)-depth.}

\label{tab:cost-summary}
\resizebox{\textwidth}{!}{\begin{tabular}{|l|c|c|c|c|c|c|c|}
\hline
Hash & $n$ (bits) & $d_{\rm fd}$ & $d_{\rm msl}$ & $Q_{\rm phys}$ (qubits) & $G_{\rm total}$ ($T$) & $T_Q$ full-depth & $T_Q$ mag.-state-lim. \\
\hline
SHA-256 & 20 & 23 & 27 & $5.59\times10^{6}$ & $3.68\times10^{8}$ & 22.3\,min & 12.6\,hr \\
SHA-256 & 30 & 27 & 29 & $7.58\times10^{6}$ & $1.18\times10^{10}$ & 11.9\,hr & 18.5\,days \\
SHA-256 & 40 & 29 & 33 & $3.34\times10^{7}$ & $3.77\times10^{11}$ & 15.8\,days & 2.17\,yr \\
SHA-256 & 56 & 33 & 37 & $4.39\times10^{7}$ & $9.66\times10^{13}$ & 11.1\,yr & 630\,yr \\
SHA-256 & 64 & 37 & 39 & $4.65\times10^{7}$ & $1.54\times10^{15}$ & 178\,yr & 10,700\,yr \\
SHA-256 & 80 & 41 & 45 & $5.93\times10^{7}$ & $3.96\times10^{17}$ & 45,500\,yr & 2.97\,million\,yr \\
\hline
SHA-256 (Jang) & 20 & 21 & 25 & $3.86\times10^{8}$ & $7.96\times10^{8}$ & 20.6\,s & 57.1\,min \\
SHA-256 (Jang) & 30 & 23 & 27 & $5.29\times10^{8}$ & $2.55\times10^{10}$ & 11\,min & 33.5\,hr \\
SHA-256 (Jang) & 40 & 27 & 31 & $3.95\times10^{9}$ & $8.15\times10^{11}$ & 5.86\,hr & 59.9\,days \\
SHA-256 (Jang) & 56 & 31 & 35 & $5.39\times10^{9}$ & $2.09\times10^{14}$ & 62.5\,days & 49.1\,yr \\
SHA-256 (Jang) & 64 & 33 & 39 & $5.55\times10^{9}$ & $3.34\times10^{15}$ & 2.74\,yr & 809\,yr \\
SHA-256 (Jang) & 80 & 39 & 43 & $7.20\times10^{9}$ & $8.55\times10^{17}$ & 701\,yr & 230,000\,yr \\
\hline
BLAKE2b & 20 & 25 & --- & $6.66\times10^{8}$ & $7.51\times10^{10}$ & 3.09\,hr & --- \\
BLAKE2b & 30 & 27 & --- & $7.13\times10^{8}$ & $2.40\times10^{12}$ & 4.12\,days & --- \\
BLAKE2b & 40 & 31 & --- & $9.41\times10^{8}$ & $7.69\times10^{13}$ & 132\,days & --- \\
BLAKE2b & 56 & 35 & --- & $9.96\times10^{8}$ & $1.97\times10^{16}$ & 92.5\,yr & --- \\
BLAKE2b & 64 & 37 & --- & $1.23\times10^{9}$ & $3.15\times10^{17}$ & 1,480\,yr & --- \\
BLAKE2b & 80 & 43 & --- & $1.62\times10^{9}$ & $8.06\times10^{19}$ & 379,000\,yr & --- \\
\hline
\end{tabular}}
\end{table}

\begin{figure}[!htbp]
    \centering
    \includegraphics[width=1\linewidth]{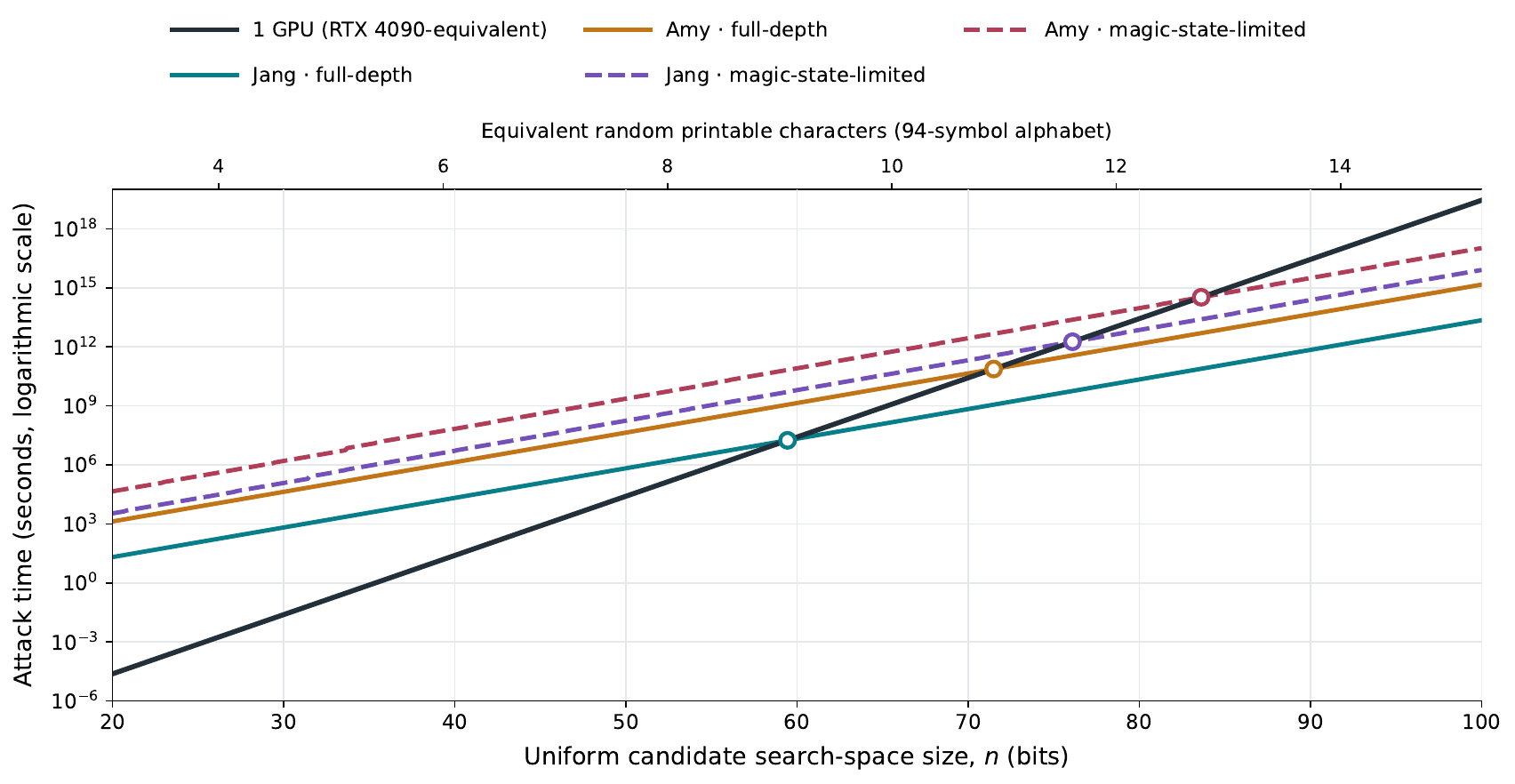}
    \caption{Estimated attack runtimes as a function of uniform search-space size for the SHA-256 circuit implementations considered in Table~\ref{tab:cost-summary}. The marked intersections indicate the crossover points at which the modelled Grover attacks match the expected runtime of a single GPU.}
    \label{fig:runtime-crossover}
\end{figure}

\section{Evaluating Quantum Attack Viability}
\label{sec:evaluation}

\subsection{Uniform Single-Target Search}
\label{sec:uniform-evaluation}

Brute-force preimage search is modelled under the assumptions in Section~\ref{sec:model}, illustrating the substantial computational and hardware resources required to implement Grover's algorithm. The reported runtimes matter only relative to a classical baseline. Hashcat operating on a single RTX~4090 achieves
$R_{\rm GPU}=22.1384$ GH/s for SHA-256
(hash mode 1400)~\cite{Hashcat4090Bench}.
We use this raw SHA-256 throughput as a reference baseline for salted SHA-256, noting that actual performance depends on the salt length and hashing implementation. The expected brute-force search time is
\(T_{\rm classical}=(2^n+1)/(2R_{\rm GPU})
\approx 2^{n-1}/R_{\rm GPU}\). Table~\ref{tab:crossover} presents the logarithmic
search-space size at which the Grover attack surpasses
the classical baseline for the modelled circuits.

\begin{table}[!htbp]
\centering
\caption{Crossover search-space size \(n=\log_2 N\) for SHA-256 against one and eight GPUs, assuming linear classical scaling. Runtime and \(Q_{\rm phys}\) are given for the single-GPU crossover using the stated quantum timing model evaluated in increments
of 0.1 bits.}
\label{tab:crossover}
{\small\setlength{\tabcolsep}{3pt}\begin{tabular}{|l|l|c|c|c|c|}
\hline
Circuit & $T_Q$ model & $n$ for 1 GPU & $n$ for 8 GPUs & Crossover runtime & Crossover $Q_{\rm phys}$ \\
\hline
Amy & Full-depth & 71.6 & 77.6 & 2,560\,yr & $4.86\times10^{7}$ \\
Amy & Mag.-state & 83.7 & 89.8 & 11.2\,million\,yr & $1.16\times10^{7}$ \\
\hline
Jang & Full-depth & 59.5 & 65.5 & 213\,days & $5.39\times10^{9}$ \\
Jang & Mag.-state & 76.2 & 82.2 & 62,100\,yr & $4.47\times10^{7}$ \\
\hline
\end{tabular}}
\end{table}
 
These crossover points are not universal thresholds, as they depend on the underlying assumptions regarding the classical baseline and the fault-tolerant architecture. The assumptions with the largest effect on runtime are the choice of hash circuit, the execution time of logical gates and magic-state supply. The surface-code cycle time and classical GPU resources also affect the crossover. The reported crossovers are conditional estimates. Since classical time increases as \(2^{n}\) and Grover's algorithm scales as \(2^{n/2}\), doubling the number of GPUs increases the crossover by two bits. In contrast, \(k\) quantum machines reduce Grover's runtime only by a factor of \(\sqrt{k}\) (see Section~\ref{sec:bruteforce}). In the full-depth model, the crossover for \(k\) GPUs is given by
\begin{equation*}
n^\star=2+2\log_2\bigl(k\,R_{\rm GPU}\,(\pi/4)\,C_{\text{oracle}}\,\tau\bigr),
\end{equation*}

Thus, changing the runtime by a factor \(f\) shifts the result by \(2\log_2 f\) bits. For instance, Amy et al.'s $200\,\mathrm{ns}$ cycle
would decrease the full-depth crossover points by
approximately 4.6 bits. With 1,000 GPUs, the full-depth crossovers increase to approximately 79 bits (Jang et al.) and 91 bits (Amy et al.), corresponding to classical attack durations of about 570 years and 2.4 million years, respectively. If key stretching increased classical and quantum evaluation costs equally, it would not affect the crossover. However, additional reversible-computation overhead may invalidate this assumption. The reversibility overhead described in Section~\ref{sec:model} increases the crossover values.

The $n=20$ and $n=30$ rows of Table~\ref{tab:cost-summary} represent uniform-search benchmarks containing $2^{20}$ and $2^{30}$ candidates. 
 At \(n=20\), a single GPU is \(8.7\times10^{5}\) (Jang et al.) to \(5.6\times10^{7}\) (Amy et al.) times faster than the quantum attack, and at \(n=30\), \(2.7\times10^{4}\) to \(1.8\times10^{6}\) times faster. Across both timing models, the single-GPU crossover
points correspond to passwords of 10--13 uniformly
random characters drawn from a 94-character alphabet.
 
We quote the optimistic full-depth figures, which exclude additional execution overheads for the chosen circuit implementations. The magic-state-limited runtimes in Table~\ref{tab:cost-summary} are $34-330$ times longer. With Amy et al.'s circuit, the quantum attack is equivalent to a single GPU when both attacks take thousands of years. Jang et al.'s depth-optimised circuit overtakes a single GPU at around seven months in the full-depth model. However, under the distillation scheme assumed here, it needs about a hundred times as many physical qubits as Amy et al.'s, so its depth optimisation trades shorter runtimes
for substantially greater physical-qubit requirements
under the assumed distillation scheme. For comparison, Gidney~\cite{Gidney2025RSA} estimates fewer than a million physical qubits for factoring RSA-2048 in under a week using Shor's algorithm, at the error rate and cycle time assumed here.
 
No crossover is computed for Argon2, since modelling only the BLAKE2b compression function does not provide an accurate comparison to the complete memory-hard computation of Argon2.

\subsection{Non-Uniform Password Distributions}
\label{sec:evaluation-dictionary}

The Grover attack costs assume favourable hardware conditions but use a brute-force method which does not take advantage of the non-uniform
distribution of human-chosen passwords and the reduction in queries it
can provide, as outlined in Section~\ref{sec:dictionary-attacks}.
Grover-based password-verification oracles will require a reversible
implementation of the hash function at a minimum.
More sophisticated methods that reduce queries will do so at added
implementation costs. Thus, if we assume no additional implementation
overheads, the results in Table~\ref{tab:cost-summary} can be used to
get optimistic estimates of the costs and runtimes of other methods.

Tables 2 and 3 of D\"{u}rmuth et al.~\cite{Durmuth2021QuantumPasswords}
give the query costs for single-target and large-scale attacks,
respectively, exploiting non-uniform password distributions. Their numerical estimates consider approximately
$6\times10^7$ distinct candidate passwords and assume
knowledge of the underlying password distribution.
We apply the per-query costs of our fastest model, the full-depth
Jang et al.\ implementation of SHA-256, and those of a single GPU
to their published query counts. Both classical and quantum
attackers benefit from the reduction in queries afforded by
non-uniform password distributions.We retain D\"{u}rmuth et al.'s assumed Grover
constant of $c=1$, costing each reported quantum
query as one Grover oracle evaluation, including
hash computation and uncomputation. The large-scale strategy additionally requires
coherent access to account-specific salts and hashes,
as Grover search is performed over users rather
than password candidates. These costs, together
with overheads omitted from the published query
estimates, are not included here. 

\begin{table}[!htbp]
\small
\centering
\caption{Estimated single-target attack runtimes using
the query counts from Table~2 of D\"{u}rmuth et al.\
\cite{Durmuth2021QuantumPasswords}.
Quantum runtimes use the full-depth Jang et al.\ SHA-256
model and exclude additional dictionary implementation
and repetition costs.}
\label{tab:dictionary-single-target}
\begin{tabular}{|l|r|r|r|}
\hline
\textbf{Distribution} & \textbf{GPU (ms)} & \textbf{Quantum (s)} & \textbf{GPU speedup} \\
\hline
Uniform & 1.355 & 198.40 & $1.46\times10^{5}$ \\
\hline
Zipf ($s=0.777$) & 0.501 & 142.34 & $2.84\times10^{5}$ \\
\hline
LinkedIn & 0.659 & 164.61 & $2.50\times10^{5}$ \\
\hline
\end{tabular}
\end{table}

\begin{table}[!htbp]
\small
\centering
\caption{Estimated average attack runtimes per compromised
account at different recovery fractions, using the query
counts from Table~3 of D\"{u}rmuth et al.\
\cite{Durmuth2021QuantumPasswords}.
Quantum runtimes use the full-depth Jang et al.\ SHA-256
model and exclude additional dictionary, coherent database
access and repetition costs.}
\label{tab:dictionary-large-scale}
\begin{tabular}{|l|r|r|r|r|}
\hline
\textbf{Distribution} & \textbf{Recovered} & \textbf{GPU (ms)} & \textbf{Quantum (s)} & \textbf{GPU speedup} \\
\hline
Uniform & 10\% & 2.579 & 198.40 & $7.69\times10^{4}$ \\
 & 25\% & 2.376 & 198.40 & $8.35\times10^{4}$ \\
 & 50\% & 2.037 & 198.40 & $9.74\times10^{4}$ \\
 & 75\% & 1.694 & 198.40 & $1.17\times10^{5}$ \\
 & 100\% & 1.355 & 198.40 & $1.46\times10^{5}$ \\
\hline
Zipf ($s=0.777$) & 10\% & 0.00150 & 4.04 & $2.69\times10^{6}$ \\
 & 25\% & 0.02137 & 15.69 & $7.34\times10^{5}$ \\
 & 50\% & 0.15493 & 48.13 & $3.11\times10^{5}$ \\
 & 75\% & 0.39750 & 94.98 & $2.39\times10^{5}$ \\
 & 100\% & 0.50139 & 154.37 & $3.08\times10^{5}$ \\
\hline
LinkedIn & 10\% & 0.00175 & 4.63 & $2.65\times10^{6}$ \\
 & 25\% & 0.02177 & 15.92 & $7.31\times10^{5}$ \\
 & 50\% & 0.30806 & 64.51 & $2.09\times10^{5}$ \\
 & 75\% & 0.64594 & 118.78 & $1.84\times10^{5}$ \\
 & 100\% & 0.65949 & 163.33 & $2.48\times10^{5}$ \\
\hline
\end{tabular}
\end{table}

Even under these optimistic assumptions, a single GPU outperforms the quantum attack in all scenarios considered. 
These estimates do not account for any of the extra implementation
costs that are necessary to deploy and benefit from a dictionary
attack. The serial QROM construction of Babbush et al.\
\cite{Babbush2018QROM} requires an additional $8(M-1)$ $T$ gates
and an increase in $T$-depth of $O(M)$ per iteration, alongside
at least $\lceil\log_2 M\rceil$ additional logical qubits for the
index-based dictionary implementation.
The additional circuit width and depth may require a larger
code distance, increasing physical-qubit requirements.

These costs depend heavily on the choice of implementation and
may be optimised beyond the estimates quoted here, but they are
not negligible. A complete resource analysis of these attacks
is therefore beyond the scope of this work.
 
\section{Conclusion}
\label{sec:conclusion}

Equating a reduction in queries with a reduction in attack time
neglects the fact that attack time is determined by both the
number of queries and the duration of each query. Under our
assumptions, the time per query in Grover's algorithm is
substantial. Each Grover oracle evaluation requires executing
a reversible hash circuit twice on error-corrected logical
qubits, with every \(T\) gate consuming a magic state under
the fault-tolerant implementation considered here. In the
full-depth model, a single Grover iteration requires between
26 ms (Jang et al.) and 1.7 s (Amy et al.), during which a
single GPU can evaluate between \(5.7\times10^{8}\) and
\(3.7\times10^{10}\) SHA-256 hashes. Under the full-depth
model, the quadratic reduction in queries compensates for
this cost at the crossover points identified in
Table~\ref{tab:crossover}, where a single GPU would already
require between seven months and 2,560 years, with
corresponding quantum physical-qubit requirements of
\(5\times10^{9}\) and \(5\times10^{7}\), respectively.

Accounting for non-uniform password distributions does not
overturn this conclusion under the assumptions considered.
Applying our per-query time estimates to published query
counts for single-target and large-scale attacks shows that,
even when the additional implementation overheads are ignored,
the reduction in queries does not offset the cost of
implementing the oracle.

Therefore, despite the quadratic speedup, the primary
constraint in Grover-based password attacks is the cost
of implementing the oracle. The critical consideration is
not the number of queries Grover's algorithm saves, but
rather the hardware requirements for running the oracle
and the time required for each query. These results suggest
that Grover's quadratic reduction in query complexity alone
does not justify increasing password-length requirements
solely to address quantum attacks.

A complete fault-tolerant resource analysis of memory-hard
password-hashing functions such as Argon2 and scrypt remains
an open problem.

Our cost model is parameterised so that these conclusions
can be reassessed as improved quantum circuit implementations,
error-correction methods and hardware performance estimates
become available.

\section*{Acknowledgements}
Dr Hannah McAleese is funded under the MTU's TU RISE Research to Impact which is co-funded by the Government of Ireland and the European Union through the ERDF Southern, Eastern $\&$ Midland Regional Programme 2021-27. Dr Murray is supported in part by Taighde {\' E}ireann – Research Ireland, under Grant number [23/RC/12197] at Rinn Quantum.

%
%
\appendix
\section{Circuit Details}
\label{appendix:circuits}
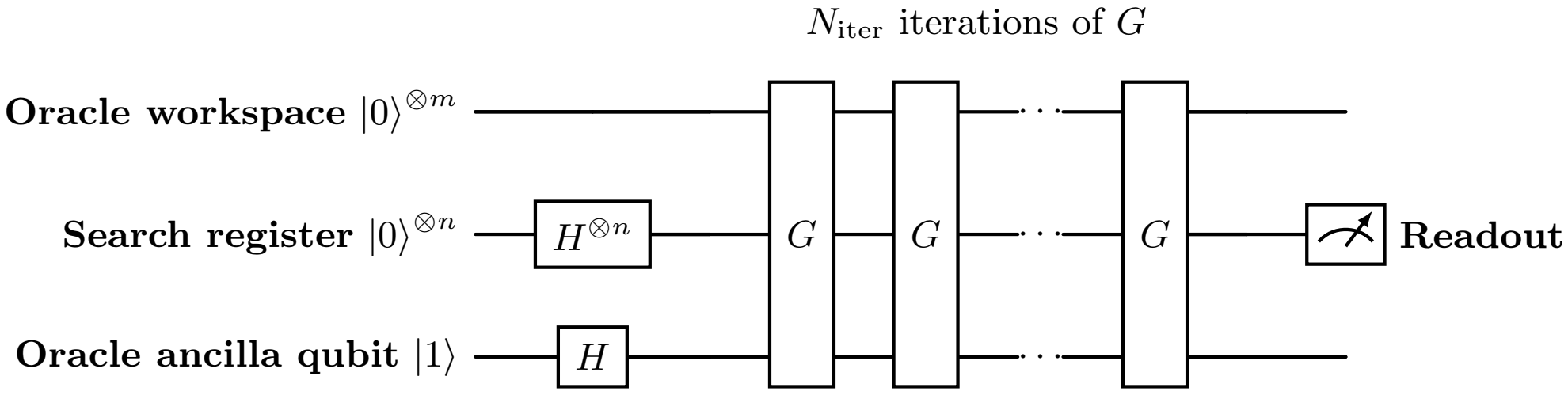
\begin{figure}[h]
    \centering
    \begin{quantikz}
      \lstick{\textbf{Oracle workspace} \(\ket{0}^{\otimes m}\)} 
        & \qw & \qw 
        & \gate[wires=3]{G} 
          \gategroup[3,steps=3,style={draw=none},background,
            label style={label position=above,xshift=0.5cm}]{$N_{\mathrm{iter}}$ iterations of $G$}
        & \gate[wires=3]{G} 
        & \cdots 
        & \gate[wires=3]{G} 
        & \qw & \qw \\
      \lstick{\textbf{Search register} \(\ket{0}^{\otimes n}\)} 
        & \gate{H^{\otimes n}} & \qw 
        & \ghost{G} 
        & \ghost{G} 
        & \cdots 
        & \ghost{G} 
        & \qw 
        & \meter{} \rstick{\textbf{Readout}} \\
      \lstick{\textbf{Oracle ancilla qubit} \(\ket{1}\)} 
        & \gate{H} & \qw 
        & \ghost{G} 
        & \ghost{G} 
        & \cdots 
        & \ghost{G} 
        & \qw & \qw
    \end{quantikz}
    \caption{High-level circuit for Grover's algorithm. The $n$-qubit search register is initialised in a uniform superposition using Hadamard gates $H^{\otimes n}$, while the $m$-qubit workspace provides temporary storage for the oracle. The ancilla qubit is prepared in $\ket{-}$ using a Hadamard gate on $\ket{1}$, enabling phase marking. The Grover operator $G=DU_f$, consisting of the diffusion operator $D$ and oracle $U_f$, is applied approximately $N_{\mathrm{iter}}\approx(\pi/4)\sqrt{N}$ times before measuring the search register.}

    \label{fig:grover-highlevel}
\end{figure}

\begin{figure}[h]
    \centering
    \begin{quantikz}
      \lstick{\textbf{Search register} \(\ket{\psi}\)}
        & \gate[wires=2]{f_h}
          \gategroup[3,steps=3,style={dashed,draw=black,rounded corners,inner sep=2pt},
            label style={label position=above,yshift=0.2cm}]{$U_f$}
        & \qw
        & \gate[wires=2]{f_h^\dagger}
        & \gate{H^{\otimes n}}
          \gategroup[1,steps=3,style={dashed,draw=black,rounded corners,inner sep=2pt},
            label style={label position=above,yshift=0.1cm}]{$D = 2\ket{\psi_0}\bra{\psi_0}-I$}
        & \gate{\shortstack{Phase:\\
            \(\ket{0}\mapsto\ket{0}\)\\
            \(\ket{x}\mapsto-\ket{x}\)\\
            for \(x>0\)}}
        & \gate{H^{\otimes n}}
        & \qw \\
      \lstick{\textbf{Oracle workspace} \(\ket{0}^{\otimes m}\)}
        & \ghost{f_h}
        & \gate[wires=2]{Z_{\mathrm{match}}}
        & \ghost{f_h^\dagger}
        & \qw
        & \qw
        & \qw
        & \qw \\
      \lstick{\textbf{Oracle ancilla qubit} \(\ket{-}\)}
        & \qw
        & \ghost{Z_{\mathrm{match}}}
        & \qw
        & \qw
        & \qw
        & \qw
        & \qw
    \end{quantikz}
    \caption{Internal structure of the Grover operator $G=DU_f$. The oracle $U_f$ first computes the hash using the reversible circuit $f_h$, then applies $Z_{\mathrm{match}}$ to compare the computed hash with the target $y$, introducing a phase flip through the ancilla $\ket{-}$. The inverse circuit $f_h^\dagger$ uncomputes the hash and restores the workspace. The diffusion operator $D=2\ket{\psi_0}\bra{\psi_0}-I$ then amplifies the marked state's amplitude using Hadamard gates and a phase flip on all nonzero computational basis states, where $\ket{\psi_0}$ is the uniform superposition over candidate passwords.}

    \label{fig:grover-internal}
\end{figure}
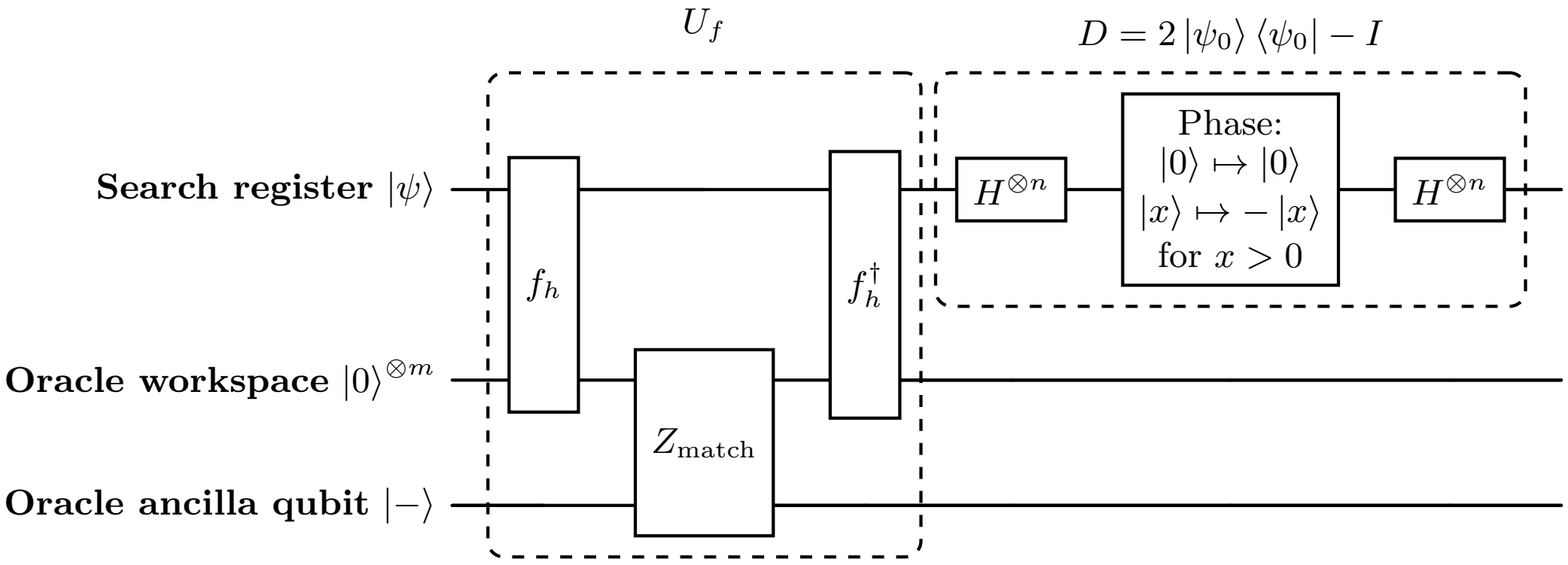

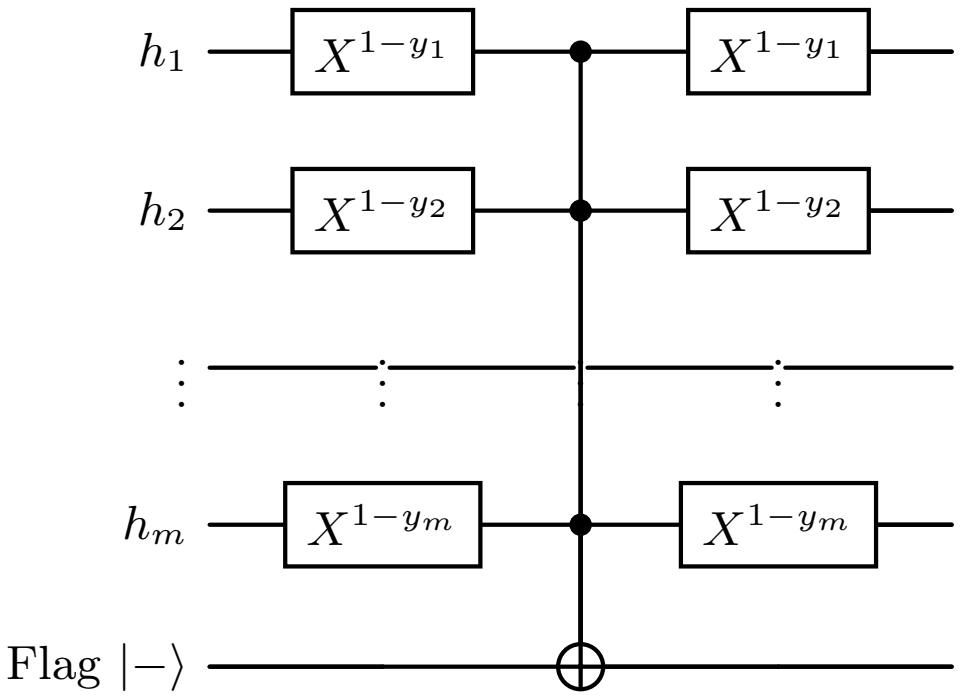
\begin{figure}[h]
\centering
\begin{quantikz}
\lstick{$h_1$} & \gate{X^{1-y_1}} & \ctrl{4} & \gate{X^{1-y_1}} & \qw \\
\lstick{$h_2$} & \gate{X^{1-y_2}} & \ctrl{3} & \gate{X^{1-y_2}} & \qw \\
\lstick{$\vdots$} & \vdots & \vdots & \vdots & \\
\lstick{$h_m$} & \gate{X^{1-y_m}} & \ctrl{1} & \gate{X^{1-y_m}} & \qw \\
\lstick{Flag $\ket{-}$} & \qw & \targ{} & \qw & \qw
\end{quantikz}
\caption{Comparator circuit $Z_{\mathrm{match}}$ that applies a phase flip when the computed hash $h(x)$ matches the target $y$. Here, $h_i$ and $y_i$ denote the $i$th bits of the computed and target hashes, respectively. The gates $X^{1-y_i}$ invert $h_i$ when $y_i=0$, allowing the multi-controlled NOT gate to act only when all hash bits match. Its target is the ancilla $\ket{-}$, which converts the controlled bit flip into a phase flip. The final $X^{1-y_i}$ gates restore the original hash register.}

\label{fig:comparator-Zmatch}
\end{figure}

\bibliographystyle{splncs04}

\bibliography{references}

\end{document}